# BERT-Based Regression Model for Enhanced Blood Pressure Prediction using Speech Signals

**Muhammad Junaid Asif [1,2*], Kainat Ali[1], Rabia Tehseen[1], and Rana Fayyaz Ahmad[2]**

[1] Faculty of IT and Computer Sciences, University of Central Punjab (UCP) Lahore 54000, Pakistan
[2] Natural Language Processing (NLP) Lab, Artificial Intelligence Technology Centre (AITeC), Islamabad 44000, Pakistan

***Corresponding author:** Muhammad Junaid Asif, Artificial Intelligence Technology Centre (AITeC), National Centre for Physics (NCP) Islamabad, Pakistan. Email: junaid.asif@ncp.edu.pk

**Abstract:**

**Background:** Arterial Blood Pressure (ABP) is a crucial risk factor that should be monitored constantly without errors to eliminate the complications of hypertension. There are cuff-based techniques and cuffless techniques that are widely used in measuring ABP. Nevertheless, conventional cuff-based methods may provide inaccurate and irregular readings because of different factors such as white-coat and masked hypertension. White-coat hypertension refers to a condition in which patients exhibit elevated blood pressure readings in clinical environments due to factors such as nervousness, anxiety, and stress. In contrast, masked hypertension occurs when patients display normal BP values during medical consultations but at elevated levels in daily life.

**Methods:** Using a BERT-based regression framework, this research paper presents an innovative approach for non-invasive ABP prediction using speech signals. We propose an approach to make use of speech acoustic characteristics and correlate them with blood pressure levels. Speech signals are analyzed using deep-learning algorithms to identify speech-relevant features, e.g., Mel-Frequency Cepstral Coefficients (MFCCs), Skewness, Kurtosis, Polyarea, Max (x, y), and Min (x, y), and enable real-time monitoring without the inconvenience of the conventional cuff-based methods. To improve variability and representativeness, we utilized a dataset of recordings of 95 participants.

**Results:** The suggested model demonstrated high predictive ability, with Mean Absolute Error (MAE) of 1.36 mmHg and 1.24 mmHg of systolic and diastolic blood pressure (SBP and DBP), respectively, and $R^2$ of 0.99 and 0.94, respectively. Training and validation loss analysis also demonstrate the effectiveness of learning and minimum overfitting. Our suggested study is a new window into more advanced telemedicine and health monitoring applications, as it implies that a portion of complex deep learning methods applied to speech signal analysis can be regarded as a good substitute for cuff-based BP measurements techniques. This precise and convenient approach to BP measurement offers enhanced patient care and driven control over cardiovascular health.

## I. INTRODUCTION

Blood Pressure (BP) is the pressure exerted by circulating blood on the walls of blood vessels and is a key clinical indicator of hypertension [1]. This pressure is essential to different physiological functions, including blood flow, delivery of oxygen, and nutrients throughout the body [2]. Hypertension is a major public health concern because cardiovascular disease (CVD), which encompasses a broad spectrum of conditions affecting the heart and vascular system, is strongly associated with elevated blood pressure [3]. Arterial blood pressure (ABP) monitoring is vital for the early diagnosis and treatment of hypertension, as well as minimizing the risk of a serious cardiovascular event, such as a heart attack and stroke [4], [5].

Blood pressure is typically measured using two values: systolic and diastolic pressure. The highest pressure in the arteries is known as systolic pressure, which is the highest-pressure level when the heart contracts, and the lowest pressure is known as diastolic pressure, and is measured right before the next heartbeat [6]. BP is usually expressed as a ratio, with 120mmHg representing normal systolic pressure and 80mmHg representing normal diastolic pressure [7]. This notation clearly represents the range of pressure levels within the cardiovascular system during the cardiac cycle [8].

Blood Pressure (BP) can be measured using invasive and non-invasive methods The invasive BP monitoring is a procedure where a catheter is inserted intravenously into an artery, which provides real-time and continuous blood pressure monitoring [9], [10]. The most common use of this technique is in Emergency Care Units (ECU) that require close monitoring of rapid physiological changes due to its accuracy. Non-invasive methods of measuring blood pressure are important in diagnosing cardiovascular diseases without exposing the patient to any physical harm. These approaches are also relevant in a clinical environment whereby the comfort of the patient is a prerequisite. Non-invasive procedures will further be divided into cuff-based and cuff-less procedures [4].

The most common non-invasive procedures to measure the BP are cuff-based, where there is an inflatable cuff around and above the upper arm to prevent the movement of blood. When the cuff is deflated, the former pressure at which the blood flow is noted and thus it is reliable to estimate systolic and diastolic BP.

Cuff-less techniques and other more sophisticated techniques like photoplethysmography (PPG) and pulse wave analysis (PWA) are in their early stages of use and still have not found their way into a normal clinical practice. Even though such methods have certain benefits, including constant follow-up and enhanced patient welfare, additional research is needed that would help prove the method and its usefulness in clinical settings.

However, some situations like masked hypertension and white-coat hypertension may result in inaccurate blood pressure measurements in the case of cuff measurements. White-coat hypertension is a condition whereby; patients are only found to have elevated blood pressure during the doctor visit. Masked hypertension is when the measurements in a doctor’s office are normal, and he or she has higher blood pressure measurements than usual in other situations. This is because, under such circumstances, patients may only record high blood pressure within the medical room, due to factors such as the size and the position of the cuff. The use of cuff-based techniques is also common in most cases; however, they are applicable only when the blood pressure is constant [11], [12].

Given the weakness of the cuff-based measurement schemes, there is a need to develop an effective cuffless method of monitoring ABP. Conventional procedures can give unreliable outcomes because they are influenced by the external factors and patient peculiarities in blood pressure. The recent technological innovations such as smart sensors and wearable devices provide future opportunities to make blood pressure monitoring processes easier and more comfortable. The implementation of emerging BP monitoring systems that meet the accuracy, usability, and the possibility of registering data under various conditions have the potential to considerably improve patient outcomes and provide active cardiovascular health management.

This article suggests a new speech-based method of tracking and monitoring blood pressure (BP) by applying deep learning algorithms. The suggested framework offers to replace a conventional cuff-based measure of BP with non-invasive acoustic speech. It is performed through the implementation of the advanced machine learning algorithms on the speech signals, revealing the matching patterns and features that can be correlated to blood pressure levels. This further makes the patient more comfortable and usable as blood pressure can be continuously checked in real time. The advantages of speech as the technique of blood pressure measuring are obtained because it is possible to make measurements in various conditions, i.e. at the hospitals or in a home without the use of excessive equipment.

This study has shown that using deep learning and speech analysis may result in significant improvements in the accuracy and usefulness of blood pressure monitoring, which will allow you to manage cardiovascular health better. The objective of this research is to create a BERT based regression model that can estimate systolic and diastolic blood pressure using speech sentences. Compared to the prior methods which utilized either the hand-crafted features or the conventional regression methods, this paper explores how contextual embeddings generated by BERT, combined with the acoustic features created by speech, can boost the accuracy of predictions in a non-invasive and contactless way. Our proposed research has the main contributions as presented below:

1. We suggest a non-invasive approach based on integration of transformer-based contextual representation with speech-derived acoustic features for predicting the level of blood pressure.
2. This study introduces a **multitask learning strategy** to jointly predict systolic and diastolic blood pressure, enabling the model to exploit the inherent physiological correlation between these parameters
3. A transformer-based structure that uses a sophisticated BERT-based regression model is presented to reveal the intricate trends and linkages in the speech.
4. Various acoustics features (Mel- frequency Cepstral Coefficients, Skewness, Kurtosis, Max/Min) are combined with transformer-based embeddings to include both prosodic and contextual information.

This paper is split into several sections to give a detailed overview of the study. Section II summarizes the available literature and related work to pinpoint the main findings and research gaps which are to be resolved by the proposed research. Section III explains the data sets and recordings of the speech in this research. Section IV outlines the methodology of the proposed research. Section V shows the results of the experiment, and a discussion is included to present the findings in relation to the current body of research. Section VI gives a conclusion which summarizes the most important findings about our study and gives recommendations on how to proceed with further research and where the investigation can be further beneficial to our knowledge and useful application.

## II. Related Work

The recent developments in artificial intelligence (AI) allow deep learning techniques to approximate blood pressure based on the principles of physiological and behavioral data available in the medical settings [1]. The alteration of blood pressure is used to classify clinical conditions, determine the potential of developing hypertension and monitor responses to treatment. Deep learning algorithms can analyze real-time data and electronic health records to support more effective treatment and diagnosis methods, thereby improving patient care, as well as personalized healthcare delivery [13].

Non-invasive blood pressure measurement methods can be further divided into two broad categories: intermittent and continuous. Intermittent methods record blood pressure at specific intervals over time and usually are cuff-based, such as palpatory, auscultatory and oscillometric techniques. Continuous techniques, on the other hand, are real-time monitors of blood pressure, and may be partially cuff-based, like volume clamp and arterial tonometry, or fully cuffless, such as pulse wave propagation and pulse wave analysis. Such continuous approaches are especially applicable in the long-term and real-world BP monitoring [14], [15]. Despite these developments, accurate blood pressure measurement remains challenging for researchers and medical professionals.

A novel approach based on Context-Aware Network (CAN), using the Electrocardiogram (ECG) and Photoplethysmography (PPG) signals, were presented to effectively model the relationship between these physiological signals and blood pressure [16]. Different steps were applied to the physiological signals, including signal pre-processing, and capturing signals across a two-second window, amplitude randomization to reduce bias introduced by sensor attachment, and extraction of frequency-domain features using the Fourier transform. Context Aggregation Network (CAN) was then used to predict the relationship between the processed signal and ABP. The proposed model achieved high level of accuracy with Root Mean Square Errors (RMSEs) of diastolic and systolic pressures of 6mmHg and 7mmHg respectively, and these are within acceptable accuracy ranges as compared to the present literature. Nonetheless, the computational complexity of the CAN makes it less suitable to be deployed in wearable applications in a real time situation. Moreover, the model cannot represent long-term physiological changes because of the rather small signal window of 2 seconds.

Joung et al. [17] proposed a model to estimate BP in real-time and non-invasively based on PPG2BP-Net using photoplethysmography signals and is built on the principles of Convolutional Neural Networks (CNNs). The subject-independent model is said to be genuine in clinical use due to the Association for the Advancement of Medical instrumentation (AAMI) requirements of accuracy, and a big sample of 4,185 subjects had been used. In comparison with conventional cuff-based solutions, the proposed solution will increase the comfort of patients and facilitate the emergence of non-invasive BP monitors to manage hypertension and assess cardiovascular status.

A new cuffless, non-invasive version of the real time BP measurement, using a microphone and electrodes to record the Electrocardiogram (ECG) was proposed by Choi et al. [18]. The system is more comfortable for the user, and it does not require calibration with Pulse Transit Time (PTT) as the main principle of measuring. The pulse waves of the blood in radial artery position are recorded on the system allowing estimation of SBP and DBP with a mean absolute error (MAE) of 2.72±3.42mmHg and 2.29±3.53mmHg, respectively. This new technology can be utilized to aid in the easier and ongoing cardiovascular health monitoring, especially in the out-patient departments. The fact that the accuracy of PTT-based techniques can be influenced by an extended spectrum of physiological causes including body temperature and vascular system rigor is one of the problems. In addition, there are also motion artifacts and background noises that may further lower the quality of measurement using a microphone.

Another author Mohammad et al. [19] offered a study using novel deep learning recurrent models to extract features of PPG waveforms and their derivatives to estimate cuff-less SBP and DBP. The proposed model was tested using a dataset of 942 subjects of the MIMIC II database that comprised of two bidirectional recurrent layers, several Long Short-Term Memory (LSTM) layers and an attention mechanism that produced impressive results. The model successfully obtained a mean absolute error of 1.81 mmHg with SBP and 1.34 mmHg with DBP indicating that the model has a lot of potential to perform reliable continuous blood pressure monitoring. Nonetheless, the architectural complexity of the model presented by the application of several LSTM and attention layers, can demand significant computation power, which could restrict it to low power or wearable gadgets.

Using photoplethysmography (PPG) signals and machine learning techniques, Nour et al. [20] proposed a cuff-less blood pressure prediction model. The authors determined 24 informative PPG characteristics and created regression analysis to estimate systolic and diastolic BP with a high degree of accuracy. Although the suggested approach demonstrates the potential of machine learning algorithms in the medical field in the future, it has several vulnerabilities, such as the need to use manually designed features, preference to the quality and variability of PPG signals. Also, other difficulties may also be encountered with the method such as extreme or drastically changing BP. The field of speech analysis and digital health is expanding rapidly. Recent advances in artificial intelligence (AI), Natural Language Processing (NLP), and deep learning have enabled the development of hardware-free solutions for BP monitoring, offering alternatives to traditional PTT-based methods that rely on ECG and PPG sensors.

Recent research studies by [21], [22] represents that the human speech signals carry different valuable physiological signals that can be used for digital health assessment. A framework based on combination of machine learning methods and speech signals was presented by Ankishan et al. [21] for cuffless monitoring of BP by utilizing the VoP features in natural speech. Different machine learning algorithms, including Support Vector Machines (SVM), k-Nearest Neighbor (k-NN), Naïve Bayes Classifier (NBC), Laplacian of Gaussian (LoG), and Voting classifier, were evaluated and compared. The proposed method achieved a classification accuracy of 86.7% for DBP using Synthetic Minority Oversampling Technique (SMOTE). Furthermore, Ankishan et al [23] proposed a comparative regression framework based on three different methods: CNN-R, SVM-R, and MLR to predict BP by leveraging the use of speech signals. Among these methods, CNN-R outperformed the others, achieving an accuracy of 93.65% and the lowest reported error value of 0.2355.

Zhang et al. [6] developed a new method that is based on a fusion of a one-dimensional squeeze-and-excitation network with an LSTM architecture (SENet-LSTM). PPG and ECG signals will be used together in this method to enhance feature extraction. The learning capabilities of the model feature learning are further enhanced using preprocessing steps to remove noise and motion artifacts. The results reported are in accordance with the accuracy standards of the British Hypertension Society (BHS) and AAMI Standards where the accuracy of classifying the BP categories is high. The research demonstrates 94 and 91 percent accuracy of SBP and DBP respectively. The suggested model based on clean and pre-processed signals can be conditionally effective to work with the real-world situation, because of background noise and motion interferences.

To a broader extent, several studies have proposed new alternatives of blood pressure monitoring with ECG and PPG data to overcome the inconvenience and discomfort of the conventional cuff-based systems. Some of the measurements include MFCCs, PWV, and PTT. Their potential is limited, however, since many of them necessitate a physical connection between sensor and body, and this can make them uncomfortable to users and limit their applicability in non-clinical and everyday life contexts. Moreover, PWV- and PTT-based measurements are hard to generalize due to physiological differences between people and typically require calibration on individual subjects. Consequently, these approaches might be adversely affected by large-scale or long-term practical implementation.

In contrast, our research introduces a novel blood pressure monitoring method based on voice signals, aiming to overcome the limitations of sensor-dependent cuff-less techniques. By leveraging advanced deep learning methods, specifically BERT-based architecture, we propose an automated system capable of predicting systolic and diastolic blood pressure levels directly from speech data. The proposed non-invasive methodology is based on acoustic attributes of speech signals and does not involve the level of discomfort that is normally perceived using traditional cuff-based and sensor-based methodologies. Various acoustic properties comprise pitch, tone which plays an important role in revealing important information relevant to cardiovascular health. To improve the prediction accuracy, the proposed framework incorporates the dedicated pre-processing and feature extraction stages designed to effectively distinguish between SBP and DBP. Overall, this approach helps to make the prediction model comfortable by eliminating the need for heavy BP measuring apparatus, making it more suitable for proactive cardiovascular monitoring in non-clinical settings. We also aim to provide a technique to offer a convenient, accurate and user—friendly alternative for existing techniques such as Pulse Wave Velocity (PWV) and Pulse Transit Time (PTT) by eliminating the need for instrument calibrations.

## III. Materials

### *3.1. Dataset:*

The dataset used in this research was obtained from GitHub (https://github.com/hankishan79/Cuffless-blood-pressure-predictions-from-speech-sentences). It is publicly accessible dataset developed by [23], [21], was used for training and testing purposes with the underlying characteristics defined in tables 1 and 2. A total of 95 participants (50 male and 45 female) contributed to the dataset. Each participant provided multiple speech recordings, which were subsequently grouped into segments for analysis, resulting in a considerably larger number of usable samples. Notably, the training and testing data are independent at subject level. The test set has the subjects whose data was not shown during the training process, guaranteeing the subject-level division and not random selection of speech fragments. This design will reduce overfitting and demonstrate more accurately how the model will generalize to unseen individuals.

Additionally, the (SMOTE) was used on the training data to create synthetic samples in the minority group. Only the training set was oversampled so that the integrity of independent tests would not be violated. The training and testing datasets (generated in the form of features_train.xlsx and features_test.xlsx respectively) were stored as completely different files so that the recordings of any of the participants did not appear in both samples. This separation at the subject level avoided data leakage and ensured that model assessment reflected true generalization with respect to unknown subjects. The sample size consisted of 5,200 training samples and 1,800 test samples, where the records of the same participant were not included in both groups [21] [22].

### *3.2. Speech Recordings:*

To investigate the interaction between speech sentences and blood pressure (BP), varying vocal activities and blood pressure (BP) were conducted throughout the 3-hour time span. The entire process of recording the speech **(as shown in Figure 01)**, underscores the methodological and well-organized way in which data were collected. The entire procedure consists of 7 various steps where the first one is initial BP measurement, and the last one is final BP measurement. The blood pressure (BP) measurements were done using the Omron M3 device. A 30-minute pause was given after the BP was measured to enable the participants to prepare. This time frame was selected to be able to achieve physiological stabilization, and to reduce the role of immediate stress, fatigue, or voice strain.

The second step included pronunciation of the vowels ***"a", "e"***, and ***"i"*** of various lengths between ***2 to 10 seconds***. The three vowels ***(a, e, and i)*** are chosen due to the acoustic distinctiveness of vowels as being the basic phonemes that are often studied in speech and phonetics literature. Formant frequencies and pattern of resonance of each vowel follow specific patterns which add the inter-speaker difference in the vocal tract structure and pitch. Physiological factors have been demonstrated to be associated with such acoustic differences; this includes stress, respiration and cardiovascular reactions. Therefore, the plays on these vowels are a significant piece of information on how the slight alterations in the voices reveal the alterations in the blood pressure. A time interval of 30 minutes also existed between the individual steps to reduce the external effects and provide consistency.

A time interval of 30 minutes also existed between the individual steps to reduce the external effects and provide consistency. The subsequent two steps involve the vocalizing and articulating the English sentence "The weather is good today", with a similar 30-minute silent interval. This simple and controlled English sentence was selected to provide a naturalistic example of speech, enabling the model to learn both discrete phoneme-level and continuous speech properties under similar recording conditions. The final step involves the recording of final BP measurement after an interval of 30 minutes. All these recordings were saved in ***.wav format***, recorded in stereo mode at a frequency rate of 48 kHz with 16-bit resolution. Ambient noise levels during recording ranged between ***45~65 dB*** [23], [21].

TABLE 1. DESCRIPTION OF PARTICIPANTS TAKEN PART IN THE RECORDING ACTIVITY

| Characteristics | Details |
| --- | --- |
| No. of participants | 95 |
| Age (Min, Max) | 20,70 |
| Inclusion Criteria | Persons with No history of neurological or neuropsychiatric disease; Moderate exercise |
| Exclusion Criteria | Persons with Pregnancy; Drug addiction; Alcohol or caffeine intake within 1 hour prior |
| Recording Details | Stereo recording at 48 kHz with 16-bit resolution |
| Ambient Noise level | 45-65 dB |
| File Format | .wav format |

TABLE 2. DATASET DESCRIPTION

| Characteristics | Females | Males |
| --- | --- | --- |
| No. of Subjects | 45 | 50 |
| No. of Speech Recordings | 45 | 50 |
| Heart Rate (Bpm) max, min, average | 111, 46.0, 75.26 | 128, 58.0, 71.25 |
| Systolic BP (SBP) max, min, average, STD | 153, 91, 114.28, 15.74 | 153, 86, 119.7, 13.73 |
| Diastolic BP (DBP) max, min, average, STD | 98, 35, 77.42, 13.30 | 91, 48, 79.88, 17.01 |
| Age max, min, average, STD | 48, 20, 29.9, 9.14 | 46, 20, 29.42, 6.37 |
| Health Conditions | All Healthy | |

## IV. PROPOSED METHODOLOGY

### *4.1. Data Pre-processing:*

Hypertension was classified into two categories based on SBP and DBP threshold values. The threshold values of SBP were set at 115mmHg, calculated based on the average values of initial and final SBP measurements. Similarly, the threshold value of DBP was set at 72mmHg, calculated based on the average of initial and final DBP measurements. A participant was marked as hypertensive if the value goes above the SBP/DBP threshold and vice versa. The results are stored in a new feature vector ***vect_2()***, while the participant's ID and names are stored in a separate vector ***vect_1()***.

### *4.2. Audio Processing:*

All the audio signals recorded were normalized to the same amplitude. The process of normalization was followed by the process of vowel detection and extraction that enhances a more precise blood pressure forecasting. All signal audio was divided into small sections to be analyzed in detail. The small segments created with a number of 2400 numbers (each quantity of 50mSec) were then extracted to provide comprehensive features. The extraction of frequency components was then done using the Fast Fourier Transform (FFT) in each segment. The spectral peaks in the resulting frequency components were analyzed subsequently, and spectral peaks are not vital in the detection of vowels. Further on, the signal was further smoothed with the help of a Gaussian window to make the estimation of amplitudes more reliable.

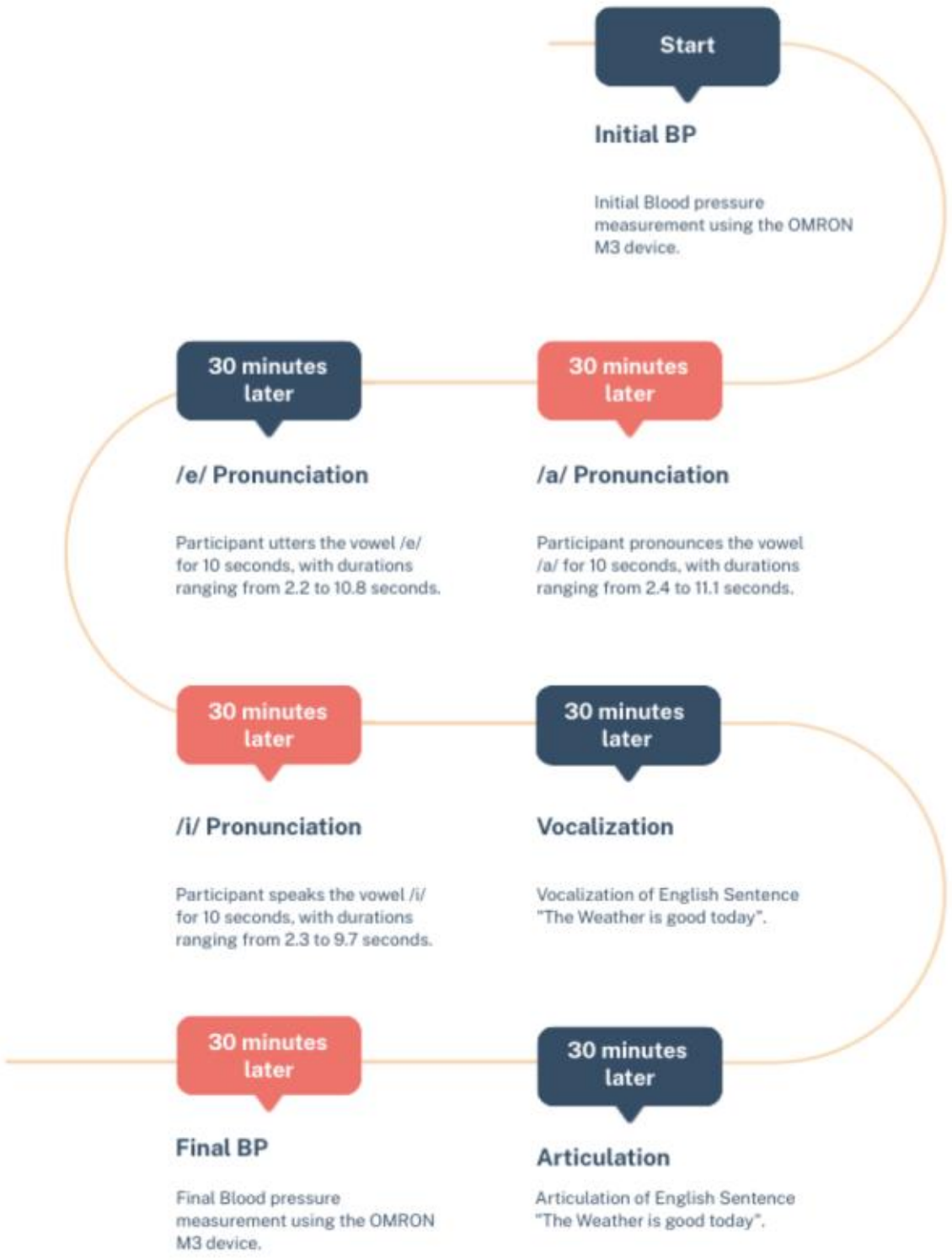

Fig 1. The speech recordings involved a series of vocal exercises and BP measurements over a 3-hour period to explore the relationship between vocalization and BP changes.

### *4.3. Features Extraction:*

In this phase, feature extraction was applied to all the audio signals after pre-processing to gain insight into the underlying speech dynamics, such as pitch and spectral and temporal features. The following are some of the extracted features:

1. **Spectral Features:** Spectral features can be different types of features, including both Mel-frequency and covering the frequency-domain constituents of the speech: spectral flatness, spectral bandwidth, spectral centroids and cepstral coefficient (MFCCs).
2. **Temporal Features:** Temporal features are required in cases where the dynamic components of speech signals, especially speech, is being explored. Market indicators that can be noted are temporal patterns, energy envelopes, and zero-crossing rate (ZCR).
3. **Pitch:** This attribute means this perceived audio frequency that plays a great role in determining the pattern of speech intonation. Since the variation of the pitch might mean different moods or even language undertone, the extractions of pitch might be useful when it comes to differentiating vowels.

The audio signals were addressed to obtain the following features:

- **Mel-Frequency Cepstral Coefficients (MFCC):** The spectrum analysis of audio was examined by recording the first 12 MFCC coefficients.
- **Skewness:** The parameter indicates the non-symmetry of amplitude distribution as well as tonal and non-tonal characteristics of audio.
- **Kurtosis:** This is also a quality which indicates whether the sharp peaks and outliers exist in audio data or not by determining the *“taildness”* of the amplitude distribution.
- **PolyArea:** This is a significant measure and is concerned with the allocation of energy but is concerned with the area under the signal and this is referred to as PolyArea.
- **Max(x,y) and Min(x,y):** These features are used to expose the dynamic range of the signal to reveal the highest and the lowest possible amplitude of the segment.

All features were extracted systematically and joined to those labels of blood pressure that were stored in vect_2(). This combination is vital to the process of establishing the connection between speech-based traits and physiological reactions. The proposed model, which would involve the correlation of audio features and blood pressure levels, would give a more thorough understanding of the physiological meanings of speech patterns. This type of analysis contributes to a better comprehension of how vocational features could be used as the indicators of underlying cardiovascular disorders and the use of speech analysis in medical diagnosis. The training was performed based on a publicly available dataset [21] utilized as the training data and testing data with given underlying characteristics presented in table 1 and 2.

### *4.4. Features Selection:*

It is an important aspect of any deep learning algorithm, as the elimination of unnecessary information helps to reduce computational requirements and improves overall accuracy of models. Converting a higher-dimensional features into lower-dimensional features not only reduces the system complexity but also improves the model's performance [21], [22]. Feature selection techniques can be classified into three categories including: supervised, semi-supervised and unsupervised [2], [24]. Methods such as Random Forests, Lasso regularization, forward sequential selection, and ***ReliefF*** are commonly used to eliminate irrelevant features in acoustic signal processing [25]. However, ***ReliefF***, often used in acoustic data classification, outperforms other approaches, achieving higher accuracies [26], [27], [28]. ***ReliefF*** reduces the dimensionality of the feature vector by eliminating irrelevant and negative features.

To optimality-select feature for prediction, 10-fold cross-validation was employed. The segregation of all data was conducted on a subject level so that the correct and impartial validation can be achieved, and that is, the recording of all the participants was kept in different locations to be used in the training and test set. In addition, cross-validation was performed in the training set with the number of folds being 10 to select the features and train the model to estimate the model stability and prevent overfitting. The validation strategy was required to assure that the performance metrics reported can indeed be reflective of the capability of the model to extrapolate to new speakers and speech samples.

According to the analysis, features such as Max (x, y) and Min (x, y) are less significant than Mel Frequency Cepstral Coefficients (MFCCs), skewness, kurtosis, and polygonal area. Positive feature weights indicate attributes that improve model’s accuracy, while negative feature weights indicate attributes that degrade accuracy. In the context of ML algorithm, Max (x, y) and Min (x, y) carry extraneous and potentially harmful information. As indicated by their larger weights, MFCCs have the most significant impact on the model's predictive performance.

### *4.5. Proposed Model:*

In this study, we proposed a framework (as shown in Fig. 2) [29] for cuffless BP prediction that integrates handcrafted acoustic features with BERT embeddings to improve regression model’s prediction accuracy. The framework uses transformer-based models to understand the contextual and semantics information embedded in speech text. Regardless of limited dataset size, we used BERT through transfer learning approach, where the proposed model uses rich and pre-trained contextual representations to capture complex speech patterns rather than being trained from scratch. In this way, the proposed approach reduces data dependency and allows the model to effectively capture complex patterns even with limited samples. After preprocessing, each audio segment was subjected to a speech feature extraction process to obtain low-level spectral and statistical characteristics, including ***MFCCs, Skewness, Kurtosis, Max (x, y) and Min (x, y)***.

Concurrently, the corresponding textual transcriptions were tokenized and processed by a BERT model to generate high-dimensional contextual embedding. These embeddings encode semantic and linguistic cues present in spoken language, such as differences in stress, emotion, and articulation, which can be related to changes in blood pressure. The BERT embeddings were then combined with the hand-crafted acoustic features to create a joint feature representation. This combined feature representation was then subsequently passed into a two-output regression network to simultaneously estimate systolic and diastolic blood pressure (BP). This combined model may now incorporate the linguistic context and acoustic-prosodic signals, the strengthens the generalization and delivers a more reliable BP estimation result. Like the CNN approach, the BERT model was trained using a labeled dataset and evaluated through cross-validation techniques.

### *4.6. Implementation Details:*

The proposed model was trained with the help of the TensorFlow framework and Hugging Face Transformers library. The implementation details for proposed model are as shown in Table 3. All the experiments were conducted on a machine with NVIDIA GeForce RTX 4070 to accelerate model training and inference. The primary architecture is the pre-trained BERT (BERT-base-uncased) that is changed to regression. The input data presented as an Excel workbook is structured numerical features. Before the training, irrelevant columns like patient identifiers and categorical labels were eliminated. Since BERT is a text input model, all numerical values of features would be encoded as strings and combined into sequences, enabling them to be text tokenized using the BERT tokenizer with a sequence length of 512 tokens. Since BERT is a text input model, all numerical values of features would be encoded as strings and combined into sequences, enabling them to be text tokenized using the BERT tokenizer with a sequence length of 512 tokens. The tokenized input was transformed into input IDs and attention masks in TensorFlow datasets. They were fed into the BERT model, and the summation of the [CLS] token was extracted as a fixed length feature representation. To prevent overfitting, a dropout layer with a dropout rate of 0.1 was applied and followed by fully connected dense layers to carry out regression.

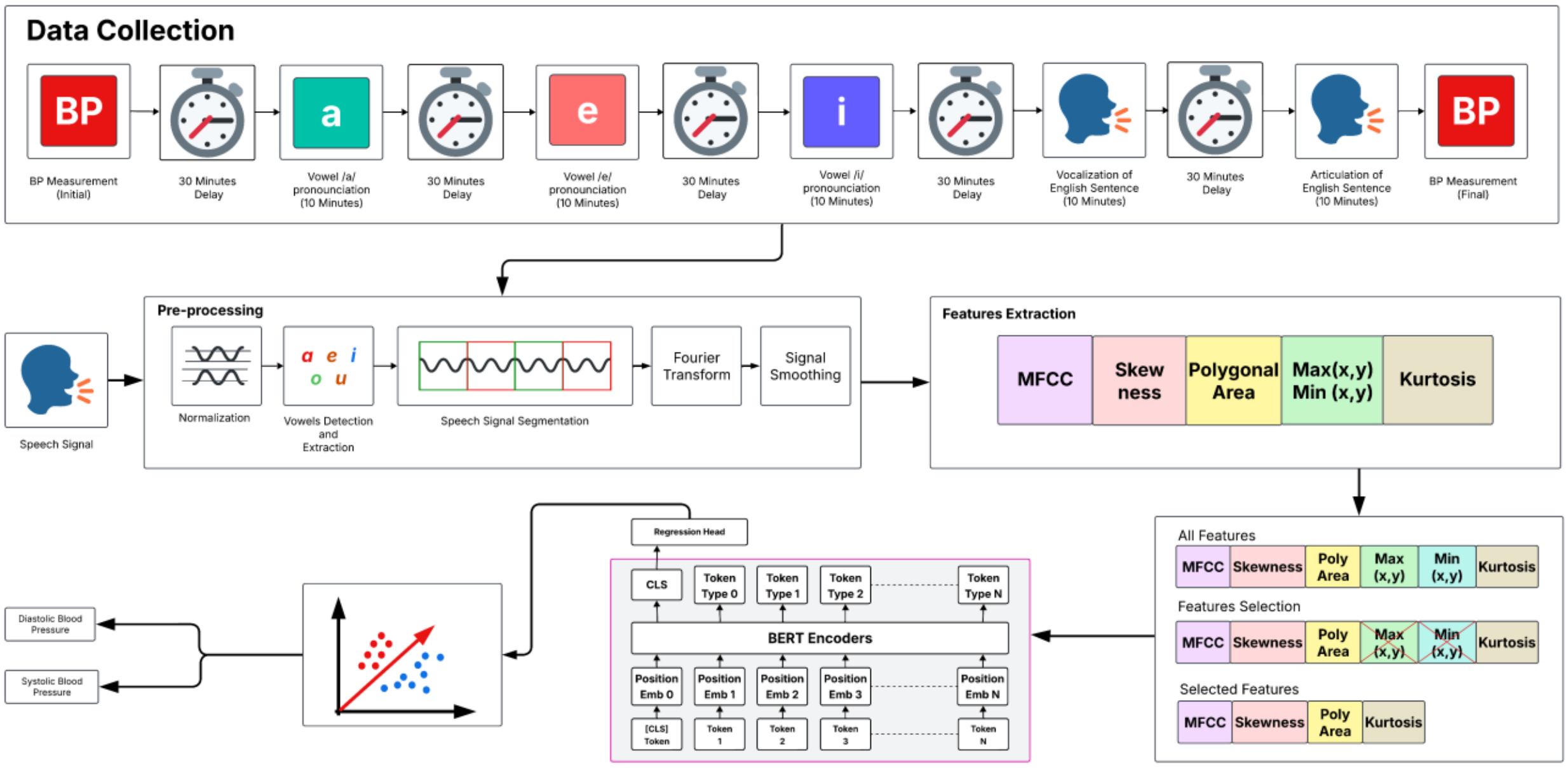

Fig 2. Proposed Architecture for BERT Regression based BP Prediction using Speech Signals

**Algorithm 1: BERT-Based Regression Framework for Predicting SBP and DBP using speech signals**

**Require:** Train and test dataset in .xlsx format containing extracted features including MFCCs, Skewness, Kurtosis, Max (x,y) and Min (x,y)

**Initialization (1-5)**

1. Define the number of epochs for training: epochs = 50
2. Import necessary libraries: pandas, NumPy, transformers, TensorFlow, Transformers, and sklearn
3. Read train and test data from .xlsx files using pandas
4. Prepare input features (MFCCs, Skewness, Kurtosis, Max (x,y) and Min (x,y) and labels from SBP and DBP
5. Apply normalization (e.g., Min-Max Scaling or Standardization)

**Dataset Preparation (6-8)**

6. Split the training and test data
7. Define a function to create TensorFlow datasets
8. Create combined datasets for SBP and DBP

**Model Definition (9-10)**

9. Define the model architecture
10. Build the BERT-Regression model for Combined datasets with two separate regressor heads: one for SBP and another for DBP.

**Model Compilation and Training (11-12)**

11. Compile the model with optimizer (Adam) and loss functions (Mean Squared Error, Mean Absolute Error and $R^2$)
12. Train the model using train datasets

**Model Evaluation (13-15)**

13. Predict SBP and DBP using the model on test dataset
14. Calculate the MSE, MAE and $R^2$ for SBP and DBP from test datasets
15. Output the results for MAE, MSE and $R^2$ for both SBP and DBP

**Return** the final prediction for SBP and DBP

TABLE 3. IMPLEMENTATION DETAILS OF PROPOSED MODEL

| Component | Description |
| --- | --- |
| Hardware | NVIDIA GeForce RTX 4070 GPU used for training (CUDA-enabled environment) |
| Frameworks and Libraries | TensorFlow, Hugging Face Transformers, NumPy, Pandas, Scikit-learn |
| Model architecture | Pretrained BERT with regression head |
| Input Representation | Tabular numerical data tranformed to string sequences to be tokenized by BERT |
| Tokenizer | BERT tokenizer (Max. Sequence Length = 512) |
| Tasks | SBP and DBP prediction (single and combined multi-output models) |
| Optimizer | Adam Optimizer |
| Learning Rate | $2x10^{-5}$ |
| Batch Size | 32 |
| Training Strategy | 1. Separate models for SBP and DBP prediction<br>2. Combined multi-output regression model |

Two modeling strategies were implemented. Systolic blood pressure and (SBP) and diastolic blood pressure (DBP) were independently trained in the former on separate regression models. In the latter approach, a joint multi-output model was developed with two parallel dense layers to simultaneously predict the values of SBP and DBP. All the models were trained on the Adam optimizer with a learning rate of $2 \times 10^{-5}$ and were optimized on mean squared error (MSE) loss function. The results of model performance relying on MSE as the primary assessment measure concerning both SBP and DBP prediction were identified using the held-out test set.

### *4.7. Evaluation Metrics:*

The performance of the proposed model was evaluated using three standard regression metrics: Mean Squared Error (MSE), Mean Absolute Error (MAE) [30], [31] , and the coefficient of determination $R^2$ score [32].

Prediction error of model was calculated by taking the average squared differences between expected and actual values, also known as Mean Squared Error (MSE). On the other hand, the interpretation of model prediction errors was assessed by taking the average absolute differences between the predicted and actual values, also known as Mean Absolute Error (MAE) [33], [34].

$$MSE = \frac{1}{n} \sum_{i=1}^{n} (y_i - \hat{y}_i)^2 \quad (1)$$

$$MAE = \frac{1}{n} \sum_{i=1}^{n} |y_i - \hat{y}_i| \quad (2)$$

| | | |
|---|---|---|
| MAE | = | mean absolute error |
| MSE | = | mean squared error |
| n | = | number of data points |
| $y_i$ | = | actual/observed values |
| $\hat{y}_i$ | = | predicted values |

$$R^2 = 1 - \frac{RSS}{TSS} \quad (3)$$

| | | |
|---|---|---|
| $R^2$ | = | coefficient of determination |
| RSS | = | sum of squares of residuals |
| TSS | = | total sum of squares |

## V. RESULTS

A comparative analysis of different frameworks proposed for systolic blood pressure (SBP) and diastolic blood pressure (DBP) prediction is presented in Table 4. The findings indicate that the new model, which was a BERT-Regression combination, is better than the current ones, with mean absolute error (MAE) of 1.36 mmHg and 1.24 mmHg of SBP and DBP, respectively. On the other hand, SBP and DBP had a corresponding coefficient of determination ($R^2$) of 0.99 and 0.94 respectively, which implies that the model can explain a significant proportion of the variation in blood pressure measurements and the model is useful in capturing the underlying BP dynamics.

TABLE 4. RESULTS OF OUR PROPOSED MODEL AND COMPARISON WITH OTHER DATASETS DESCRIPTION

| Work | Method | Dataset | Performance Evaluation | | | | | | | |
|---|---|---|---|---|---|---|---|---|---|---|
| | | | **Systolic Blood Pressure (SBP)** | | | | **Diastolic Blood Pressure (DBP)** | | | |
| | | | **MAE** | **RMSE** | **MSE** | **$R^2$** | **MAE** | **RMSE** | **MSE** | **$R^2$** |
| [35] | SVM | MIMIC II (1000 subjects) | 12.38 | - | | - | 6.34 | - | | - |
| [36] | | 7000 samples from 32 pat | 11.64 | - | | - | 7.62 | - | | - |
| [37] | | 15,000 PPG heartbeats | 3.8 | - | | - | 2.21 | - | | - |
| [38] | AdaBoost | MIMIC II, 942 subjects | 8.22 | - | | 0.78 | 4.17 | - | | 0.72 |
| [39] | SVR | MIMIC II (910 good PPG pules cycles) | 8.54 | - | | - | 4.34 | - | | - |
| [40] | GBR | MIMIC II (2842 samples from 12,000 data points) | 4.33 | - | | - | 2.54 | - | | - |
| [41] | XGBoost | MIMIC III (9.1 × 106 PPG pulses from 1080 subjects) | 3.12 | - | | 0.95 | 2.11 | - | | 0.91 |
| [23] | CNN-R | 95 Subjects (50 Males and 45 Females | - | 1.1731 | | - | - | 0.9215 | - | - |
| | SVM-R | | - | 1.1987 | | - | - | 0.9754 | - | - |
| | MLR | | - | 1.2345 | | - | - | 1.1205 | - | - |
| **Our Proposed** | **BERT - Regression** | | **1.36** | **-** | **0.96** | **0.99** | **1.24** | **-** | **0.85** | **0.94** |

We achieve a great score in MAE and $R^2$ in our proposed BERT-Regression model compared to the traditional machine learning models such as AdaBoost and Support Vector Machines (SVM) which score less on small datasets. Overall, it has been seen that the XG-Boost and the Gradient Boosting Regressor (GBR) that are able to work with higher datasets are the most effective ones in predicting SBP. XG-Boost presented a high degree of prediction performance with an $R^2$ of 0.95 and MAE of 3.12. The traditional approaches, including the one employed by [35] are not that successful and more deviated compared to the values measured. Such findings demonstrate the importance of powerful algorithms and high-volume datasets to increase the accuracy of BP estimation.

Despite the high predictive performance of proposed model (MAE = 1.3 mmHg, $R^2 = 0.99$), these results should be interpreted with certain caution due to relatively small size of the dataset and limited demographic diversity. To reduce overfitting, the data were split at the subject level, and a 10-fold cross-validation scheme was used to evaluate the robustness of the models. Despite these measures, it is possible that the high-performance measures may reflect the dataset-related features. Future research will thus involve cross-dataset validation, the inclusion of larger and more diverse populations, and testing under real-world settings to improve the reliability and clinical potential of the mode

The training and validation loss curves ***(as shown in Fig. 3)*** across epochs demonstrate a notable convergence, signifying the model's successful learning behavior during training. Initially, the high training loss decreases rapidly, indicating the model's ability to learn from the training dataset. The steady decline in the validation loss as the training loss decreases suggests that not only does the model successfully fit the training data, but also, it is good at predicting new, and unseen data. Both losses stabilize towards low values at the end of the training stage, indicating the existence of a well-fitting model with low overfitting. This trend demonstrates the effectiveness of the proposed architecture and the training methodology that can be applied to real-life situations and provide reliable predictions.

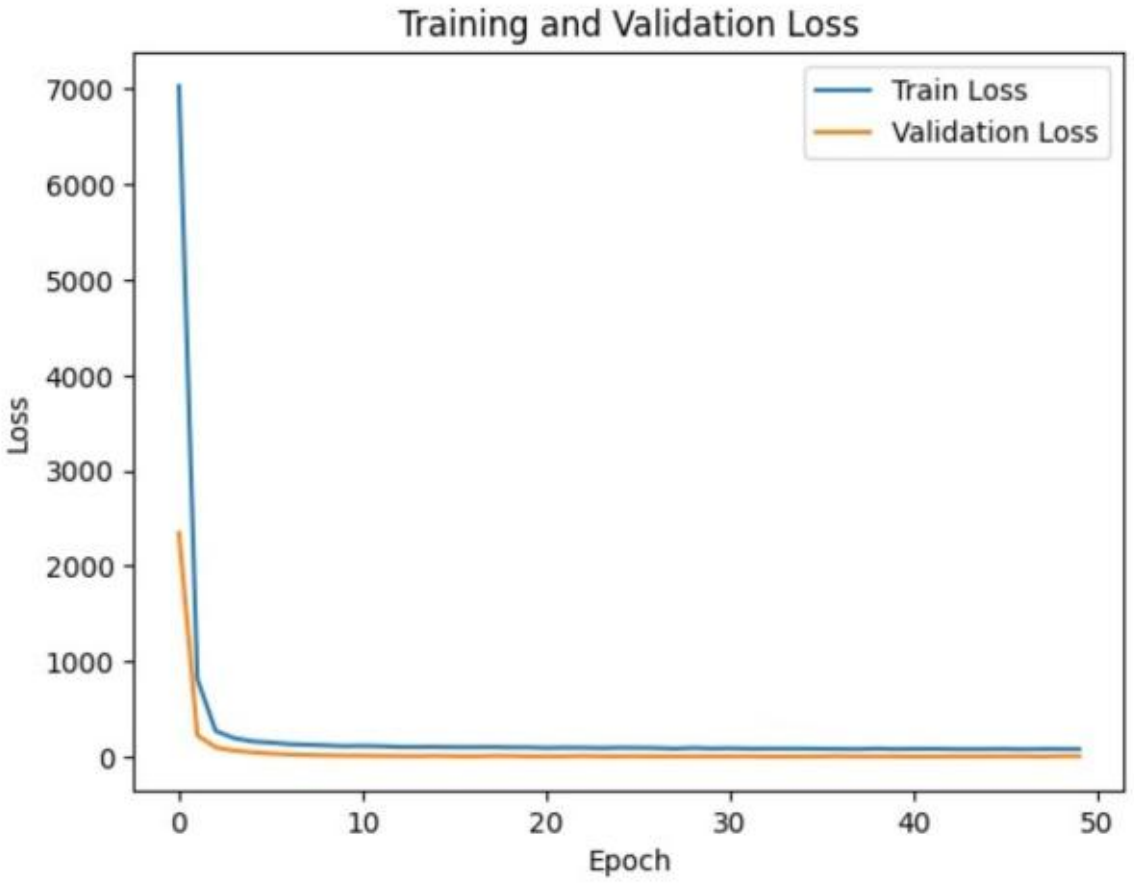

Fig 3. Training and validation loss illustrating the proposed model over epochs.

The feature correlation heatmap ***(as shown in Fig. 4)*** provides a visual representation of the correlation among several health measures, and the results give strong correlations that can be used to conduct additional analysis. Notably, height/weight has the highest correlation (0.70), and this implies that there is predictability regarding height/weight in accordance with normal physiological tendencies. Moreover, the moderate correlation between SBP and DBP (0.83) indicates that variations in one of them might be correlated with variations in the other that are significant to the state of cardiovascular health. The fact that certain health parameters can influence broader health classifications is further supported by the fact that there are correlations with indicators of mixed classes, and that further research is necessary to define whether causal relationships exist. Under these conditions, this heatmap can be considered an effective tool to identify significant variables that need further study in terms of health outcomes.

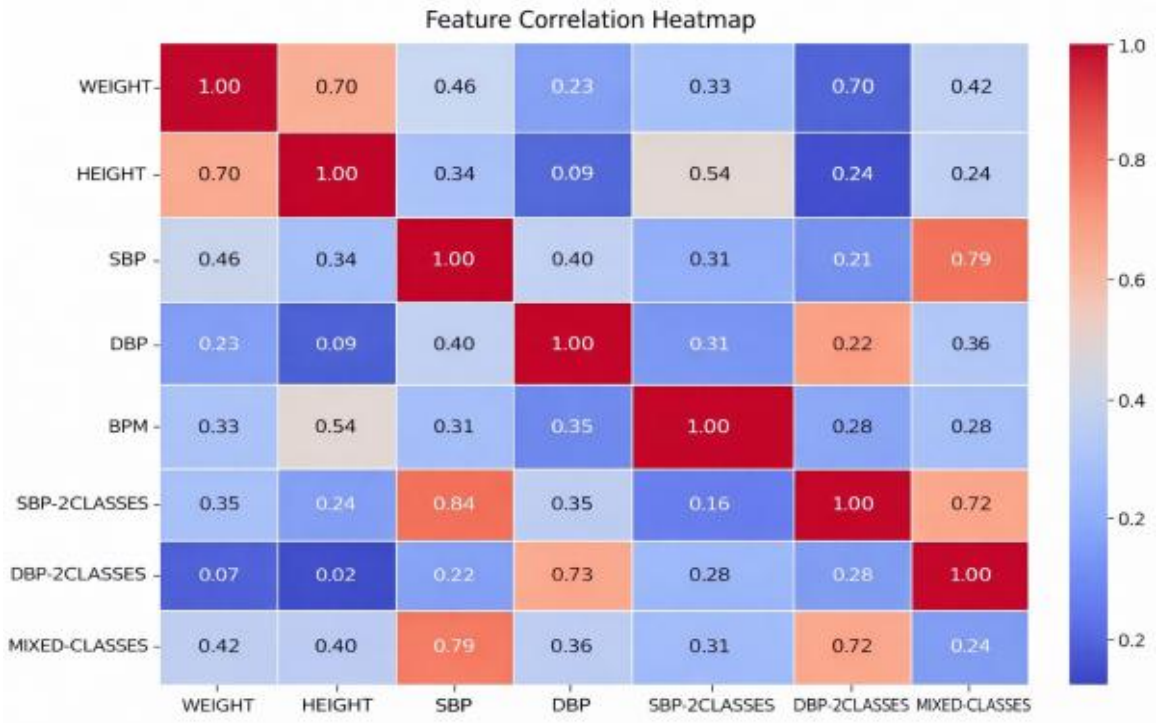

Fig 4. Confusion matrix displaying classification results and model performance.

## *5.1. Ablation Experiment:*

An ablation study ***(as presented in Table 5)*** using different baseline configuration was performed to investigate the robustness of proposed framework and quantify the contribution of different architectural components. The analysis is focused on understanding the effect of handcrafted acoustic features, transformer-based contextual modeling and learning strategies on blood pressure prediction performance. The first ablation configuration used a traditional deep neural network that was only trained on handcrafted acoustic and statistical features only, such as MFCCs, skewness, kurtosis, and max/min descriptor. Feature normalization was performed by using standard scaling, and various regularization methods like batch normalization, dropout, L2 regularization, early stopping and adaptive learning rate scheduling were adopted to overcome over fitting. Despite all these measures, this model resulted in a mean absolute error (MAE) of 3.38 mmHg, a mean squared error (MSE) of 14.45 and an $R^2$ score of 0.88. These findings show that hand crafted features are inadequate to reflect the complexity and nonlinearity of the connections between speech characteristics and blood pressure.

The second ablation configuration added a Transformer-based regression model based on BERT for the independent prediction of the systolic blood pressure (SBP). Compared with the handcrafted feature-based model, this configuration came out with a significantly better performance with a MAE of 2.38 mmHg, MSE of 8.76, and an $R^2$ score of 0.93. This improvement reflects the effectiveness of transformer-based contextual representations in capturing higher-level speech patterns of physiological states. However, learning SBP alone limits the model's capacity to take advantage of physiological dependencies between systolic and diastolic blood pressure. The third ablation configuration was a combination of two independent BERT based regression models trained separately for systolic and diastolic blood pressure. While this approach has the advantage of having transformer representations for both SBP and DBP, the models are trained separately without shared representations and joint optimization. As a result, while this configuration does better than the single-task BERT model, it is still less than the proposed multitask framework because there are no cross-task regularization and shared learning.

Overall, the ablation study shows consistent progress in terms of performance from handcrafted feature-based learning to transformer-based modeling, and single-task to joint multitask learning. These results demonstrate that the superior performance of the proposed framework is not simply a result of increased model complexity but rather is the synergistic integration of the contextual transformer embeddings as well as multitask learning that can model systolic and diastolic blood pressure jointly.

TABLE 5. ABLATION STUDY RESULTS WITH DIFFERENT MODELS

| Feature Representation | Learning Strategy | MAE | MSE | $R^2$ |
|---|---|---|---|---|
| Handcrafted acoustic features | Classical DNN | 3.38 | 14.45 | 0.88 |
| BERT embeddings | Single-task SBP regression | 2.38 | 8.76 | 0.93 |
| BERT embeddings | Independent SBP & DBP models | **1.95 (For SBP)**<br>**1.86 (For DBP)** | **2.85 (For SBP)**<br>**2.47 (For DBP)** | **0.90 (For SBP)**<br>**0.91 (For DBP)** |
| BERT + multitask learning | Joint SBP & DBP regression | **1.36 (For SBP)**<br>**1.24 (For DBP)** | **0.96 (For SBP)**<br>**0.85 (For DBP)** | **0.99 (For SBP)**<br>**0.94 (For DBP)** |

### *5.2. Limitations:*

Despite the encouraging results, this study has several limitations. The dataset size (95 participants) is relatively small and may limit the generalizability of the proposed model. The high predictive accuracy should be interpreted with caution, though subject-level data separation and 10-fold cross-validation were used to minimize overfitting. Therefore, the proposed approach is best viewed as proof-of-concept and future research will involve testing the model on larger and more varied datasets, as well as further robustness testing, such as cross-dataset testing and testing on real-world deployment. To evaluate additional clinical reliability and practical applicability of the suggested approach, such efforts are necessary.

Even though subject-level splits and 10-fold cross-validation were applied to reduce over-fitting, the high $R^2$ score is quite significant which indicates that further experiments involving larger and more varied populations are needed. The future should be focused on cross-dataset validation, heterogeneous population, testing under the conditions of natural, realistic, diverse, and spontaneous speech to strengthen the strength and external validity of the proposed solution. It is also possible to extend this research with the help of a dataset consisting of more speeches of people belonging to various professions and with more variety, in terms of sentence structure, emotional coloring, and the context of the conversation.

## VI. CONCLUSIONS

Notably, the use of sophisticated algorithms, such as BERT for regression, yields encouraging results with an $R^2$ score of 0.99 and an MAE of 1.36 mmHg, indicating that these models are exceptionally good at identifying the underlying patterns in the data. The dataset’s diversity and size are also important factors in model performance. Filippo Attivissimo's [41] results demonstrate that studies using large datasets, such as the MIMIC III database, which contains over 9 million PPG pulses, consistently achieve better performance outcomes.

Our proposed solution based on the BERT regression on a smaller sample of 95 subjects, with a resulting $R^2$ of 0.99 with SBP, was, however, able to outperform many other traditional ones. These findings present the possibility of more credible health monitoring solutions since the need to use both advanced algorithms and pertinent datasets to enhance predictive accuracy in estimating blood pressure is emphasized.

The findings suggest the feasibility of using speech-based BERT regression for non-invasive blood pressure prediction. Nevertheless, given the small data size and controlled experiment, these results should be interpreted as preliminary. The approach still needs further large-scale and cross-domain testing before it can be used in real-world or clinical settings.

## ACKNOWLEDGEMENTS

We acknowledge the assistance of AI tools such as ChatGPT for English language and grammar, but only in the introduction and literature review sections of this manuscript. It is important to note that all other sections of this manuscript are original and were not modified by AI tools, which were applied exclusively to improve the language. The research findings, analysis, methodology, study design, and conclusions presented in this research work are entirely our independent contributions.

## ADDITIONAL INFORMATION AND DECLARATIONS

### Competing Interests

The authors declare that they have no competing interests.

### Ethical Statement

The present study utilized the publicly available ***Cuffless-blood-pressure-predictions-from-speech-sentences*** obtained from https://github.com/hankishan79/Cuffless-blood-pressure-predictions-from-speech-sentences. No new data were collected from human participants, and the authors had no direct interaction with participants or access to personally identifiable information. The dataset was de-identified prior to public release. Therefore, this study constituted secondary analysis of an existing publicly available dataset, and separate ethical approval was not sought by the authors. The original data collection was conducted under the ethical and regulatory requirements reported by the dataset providers, and the data was used in accordance with the repository's applicable terms of use.

### Data Availability:

The dataset used in this research was obtained from the GitHub repository “Cuffless-blood-pressure-predictions-from-speech-sentences” and is publicly available at: https://github.com/hankishan79/Cuffless-blood-pressure-predictions-from-speech-sentences.

### Abbreviations

The following abbreviations are used in this manuscript:

| | |
|---|---|
| BP | Blood Pressure |
| ABP | Arterial Blood Pressure |
| AAMI | American Association of Medical Instrument |
| SBP | Systolic Blood Pressure |
| DBP | Diastolic Blood Pressure |
| BERT | Bidirectional Encoder Representations from Transformers |
| MFCC | Mel-Frequency Cepstral Coefficients |
| MAE | Mean Absolute Error |
| MSE | Mean Squared Error |
| PPG | Photoplethysmography |
| PWV | Pulse Wave Velocity |
| PTT | Pulse Transit Time |
| SVM | Support Vector Machines |
| ANN | Artificial Neural Network |
| SVR | Support Vector Regressor |
| GBR | Gradient Boost Regressor |
| CNN-R | Convolutional Neural Network – Regression |
| MLR | Multiple Linear Regression |
| MIMIC | Multiparameter Intelligent Monitoring in Intensive Care |
| XGBoost | Extreme-Gradient Boosting |
| ZCR | Zero Crossing Rate |